\documentclass{JCIN22}
\usepackage{lettrine}
\usepackage{setspace}
\usepackage{array}
\usepackage{makecell}
\usepackage{graphicx}
\newcommand{\revmeanstd}[2]{\mbox{#1{\tiny\color{black}$\pm$#2}}}
\DeclareMathAlphabet{\mathcal}{OMS}{cmsy}{m}{n}

\begin{document}
\ArticleType{Research paper}
\Year{2026}
\title{WiFo-MiWorld: Multimodal Sensing and Communication World Model with Wireless Foundation Model}{}

\author[1]{Xuanyu Liu}
\author[1]{Xiang Cheng}
\maketitle

{\bf\textit{Abstract---}
Next-generation wireless networks and embodied intelligent systems increasingly demand deeply integrated sensing and communication to form a unified understanding of the physical world, anticipate its evolution, and support more informed planning and action. However, existing sensing--communication approaches mainly target task-specific fusion or generalizable representation learning, while prevailing world models remain largely vision-centric, overlooking wireless observations and channel dynamics. To bridge this gap, we propose WiFo-MiWorld, a multimodal sensing--communication world model that integrates wireless foundation model priors with a pre-trained dynamics backbone in a shared predictive state space. WiFo-MiWorld first learns predictive multimodal representations through spatiotemporal masked reconstruction and cross-modal alignment, and then adapts the dynamics backbone via parameter-efficient low-rank updates. It learns a predictive world state that supports RGB generation, wireless channel evolution modeling, and embodied trajectory planning. Experiments demonstrate improved multi-task prediction, cross-modal complementarity, few-shot generalization, and transfer across dynamics backbones with favorable computational efficiency.

}

\barefootnote{Xuanyu Liu and Xiang Cheng are with the State Key Laboratory of Photonics and Communications, School of Electronics, Peking University, Beijing 100871, China (e-mail: xyliu25@stu.pku.edu.cn; \\xiangcheng@pku.edu.cn).}

\begin{figure*}[t]
\centering
\includegraphics[width=\textwidth]{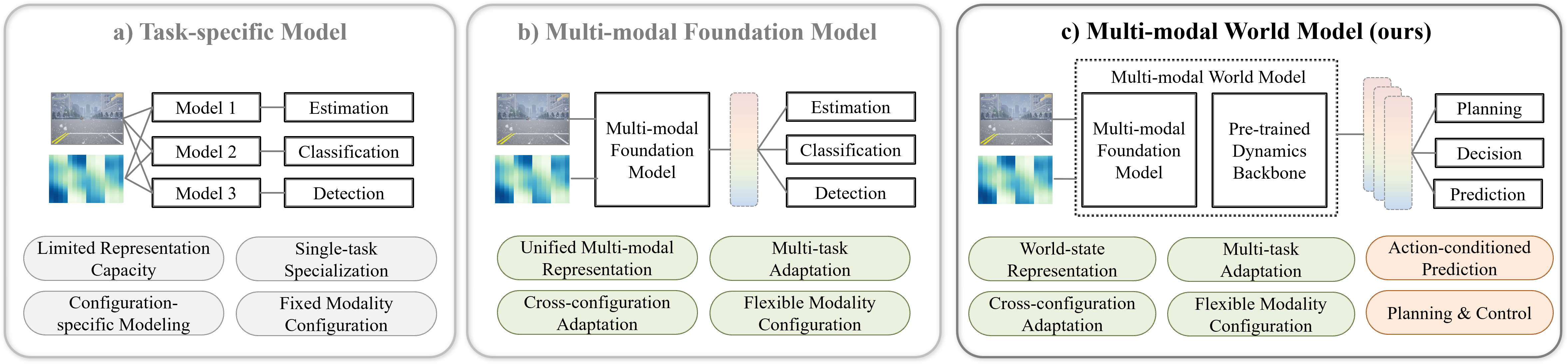}
\caption{Comparison of three paradigms for multimodal sensing--communication intelligent integration.}
\label{fig:paradigm_comparison}
\end{figure*}

\section{Introduction}

\lettrine[lines=2]{E}{}mbodied intelligence enables sustained interaction with the physical environment through perception, reasoning, and action, supporting emerging applications such as autonomous driving, unmanned aerial vehicles, and mobile robotics \cite{liu2025embodied,liu2025cyberphysical}. To achieve reliable closed-loop decision-making, embodied agents must not only perceive the current environment but also infer how the physical world evolves over time. Meanwhile, wireless communication plays an increasingly important role in device--edge collaboration and multi-agent cooperation by enabling information sharing, distributed intelligence, and coordinated actions \cite{huang2025v2x,li2025embodiededge,charalambous2026goal}. Therefore, future embodied networks require a unified understanding of both environmental dynamics and wireless propagation evolution.

The coupling between sensing and communication originates from the shared physical world. The same objects, geometry, and motions observed by sensors also determine wireless propagation characteristics. However, conventional approaches usually treat perception and communication as independent problems: sensory observations are used for environmental understanding, whereas channel measurements are optimized separately for communication objectives \cite{cheng2024som}. Such separation prevents exploiting the complementary information between modalities. Visual observations suffer from limited fields of view, occlusion, and illumination variations, while wireless signals naturally contain information about hidden regions through reflection, diffraction, and penetration effects \cite{adib2013wivi}. Conversely, communication models based only on historical channel measurements lack explicit knowledge of scene evolution and dynamic blockage. Synesthesia of Machines (SoM) provides a unified perspective by exploiting correlations among heterogeneous observations, including vision, radar, LiDAR, and wireless signals \cite{cheng2024som}.

Existing sensing--communication studies have demonstrated the benefits of multimodal information for applications such as beam tracking \cite{klautau2019lidar,alrabeiah2020cameras,charan2022drone,jiang2021beam}, channel prediction \cite{mundlamuri2023sensing,yang2021deep}, blockage prediction \cite{demirhan2022blockage}, and proactive communication optimization \cite{zhang2024mmff}. Recently, wireless foundation models (WFMs), including WiFo-M$^2$ \cite{zhang2026wifom2}, WMFM \cite{farzanullah2025wmfm}, and PHYFM \cite{yazdnian2026phyfm}, have further introduced large-scale pre-training to learn transferable sensing--communication representations. However, these models mainly focus on representation learning or task-specific adaptation. They do not explicitly model the temporal evolution of the joint physical state, i.e., how the environment and wireless propagation evolve together over time. Consequently, existing WFMs cannot be directly connected to world models, since a world model requires not only informative observations but also a predictive latent state transition mechanism.

World models provide a promising framework for learning compact environmental states and their temporal evolution \cite{ha2018world,hafner2025dreamer}, as shown in Fig.~\ref{fig:paradigm_comparison}. A straightforward solution is to jointly pre-train a multimodal world model from scratch. However, this requires simultaneously learning modality-specific representations, cross-modal interactions, and long-term dynamics, resulting in substantial data and computational costs. Another possibility is to extend a pre-trained visual world model with wireless observations. Recent studies on adapting visual dynamics models demonstrate that pre-trained dynamics priors can significantly reduce the cost of learning future-state prediction \cite{rigter2024avid,huang2026vid2world}. Nevertheless, directly injecting wireless observations into such models remains challenging because wireless signals and visual observations differ significantly in structure, semantics, and temporal characteristics.

To address the modality gap, we propose WiFo-MiWorld, which introduces a sensing–communication foundation model as a unified observation interface for a pre-trained visual world model. Rather than directly injecting CSI into an image-centric dynamics backbone, the foundation model maps heterogeneous RGB and CSI observations into a shared latent space, allowing wireless information to be naturally incorporated into world-state modeling. Importantly, we further equip the foundation representation with temporal evolution modeling through temporal masked reconstruction. Different from existing wireless foundation models that mainly emphasize transferable representations for downstream tasks, our encoder is explicitly trained to infer future multimodal observations from historical context, making its latent representation better aligned with the predictive nature of world models.

A second challenge is the mismatch between the temporal resolutions of sensing and communication tasks. Scene semantics typically evolve at a relatively slow rate, whereas wireless channels may exhibit much faster variations. WiFo-MiWorld therefore adopts a hierarchical slow–fast prediction framework: the world model operates at the scene timescale to predict a slowly evolving global world state, while task-specific heads combine this state with current observations to capture fine-grained dynamics at their native frequencies. In particular, high-rate channel prediction can exploit the global environmental prior without repeatedly executing the entire world model at the channel sampling rate. Beyond computational efficiency, using a pre-trained sensing–communication foundation model as the modality interface also provides a more general way to extend existing world models to wireless observations. Since the interface learns transferable multimodal representations rather than being tailored to a specific dynamics backbone, it can be efficiently coupled with different pre-trained world models through lightweight adaptation, avoiding the need to redesign and train a new wireless encoder for each backbone. The main contributions of this work are summarized as follows:

\begin{itemize}

\item We propose WiFo-MiWorld, a multimodal sensing--communication world model that integrates visual environmental observations and communication-channel information into a shared dynamics modeling framework. It jointly supports environmental prediction, wireless-channel prediction, and ego-trajectory planning by capturing the coupled evolution of the physical environment and wireless propagation.

\item {\color{black}We develop a predictive sensing--communication representation interface and a two-stage adaptation strategy to extend pre-trained visual dynamics to the wireless domain. The proposed interface incorporates temporal predictive supervision into shared--specific representation learning, enabling the modeling of coupled scene and propagation evolution while preserving modality-specific structures. Through progressive representation learning and low-rank dynamics adaptation, we integrate wireless representation priors and visual dynamics priors into a unified predictive state space. A slow--fast hierarchical prediction architecture is further devised to accommodate the disparate sampling rates of sensing and communication modalities.}

\item We conduct a systematic evaluation of multi-task prediction performance, cross-modal complementarity, robustness under heterogeneous CSI dimensions and bandwidth configurations, few-shot generalization, transferability across different dynamics backbones, and computational efficiency.
    
\end{itemize}

\section{Related Work}
\subsection{Multimodal World Models}

World models learn compact environmental states and their temporal evolution from observation histories, supporting prediction and decision-making through latent dynamics \cite{ha2018world,hafner2025dreamer}. In autonomous driving, recent studies have extended visual world models to heterogeneous sensors. MUVO fuses camera and LiDAR observations through a geometric voxel representation and predicts future multimodal observations \cite{bogdoll2023muvo}. BEVWorld projects multimodal inputs into a unified BEV latent space for future-scene prediction \cite{zhang2024bevworld}, while UniDriveDreamer aligns video and LiDAR latent distributions and jointly models their geometric and temporal relationships \cite{zhao2026unidrivedreamer}. These approaches demonstrate the effectiveness of shared latent spaces for multimodal dynamics modeling. However, they generally construct dedicated representations and dynamics for a predefined set of perception sensors, with a primary focus on visual and geometric scene evolution. They do not address how a structurally distinct wireless modality can be introduced into an existing visual world model while preserving its pre-trained dynamics prior.

Another line of research focuses on reusing pre-trained visual or generative models. AVID adapts a pre-trained image-to-video diffusion model for action-conditioned prediction through a lightweight adapter \cite{rigter2024avid}, while RAE-NWM models action-conditioned transitions in a pre-trained visual representation space \cite{zhang2026raenwm}. These studies demonstrate the value of reusing pre-trained visual priors, but do not consider modality extension beyond the visual domain. At the wireless-system level, Han \emph{et al.} jointly model environmental dynamics, channel evolution, and agent mobility to support sensing--communication--decision coordination through latent rollouts \cite{han2026scd}. Their focus is system-level closed-loop optimization rather than connecting wireless observations to pre-trained visual dynamics. In contrast, WiFo-MiWorld uses a sensing--communication foundation model as a predictive representation interface between heterogeneous RGB--CSI observations and pre-trained visual world models. This interface transfers wireless representation priors to bridge the modality gap, can be efficiently coupled with different dynamics backbones, and further supports scene and channel evolution at their distinct temporal resolutions.

\subsection{Wireless Foundation Models}
Wireless foundation models aim to learn general channel representations from large-scale heterogeneous wireless data, enabling knowledge transfer across channel scenarios, system configurations, and downstream tasks. Early representative works explored complementary generalization capabilities. LWM focused on data-efficient adaptation under limited training data through masked channel modeling \cite{alikhani2024lwm}, while the contemporaneous WiFo was the first to demonstrate zero-shot channel prediction across heterogeneous configurations by exploiting the space--time--frequency structure of 3D CSI \cite{liu2024wifo}. Moreover, subsequent studies in the WiFo series \cite{liu2026wifocf, wen2026wifoe, yang2026wifomud} introduced task-oriented pretraining for broader wireless tasks, further extending the transferability of learned representations across diverse wireless settings. 
{\color{black} The prompt-enabled large AI model in \cite{guo2026prompt} exploits channel-distribution prompts to enhance cross-scenario CSI feedback, while WirelessGPT \cite{yang2026wirelessgpt} employs generative pre-training to learn transferable channel representations for multiple wireless tasks.} 
These advances establish a strong representation basis for handling CSI heterogeneity and cross-task generalization, although transferring such wireless representations to a visual dynamics backbone still requires an additional alignment mechanism.

Multimodal foundation models extend this basis to sensing--communication relationships. WiFo-M$^2$ uses contrastive pre-training to infer future out-of-band channel-aware features from sensory histories and provides these features to different wireless transceiver tasks \cite{zhang2026wifom2}. WMFM aligns camera and channel embeddings through contrastive learning, then freezes the encoders and trains lightweight heads for localization and line-of-sight classification \cite{farzanullah2025wmfm}. PHYFM introduces a physical token to capture cross-modal correspondences governed by electromagnetic propagation and transfers the learned features to multi-antenna optimization, channel estimation, and localization \cite{yazdnian2026phyfm}. WiFo-MiSAC jointly processes CSI, radar, and environmental maps through unified tokenization and a shared--specific disentangled mixture-of-experts architecture, combining masked reconstruction with contrastive alignment to retain common and modality-specific information \cite{liu2026wifomisac}. 
{\color{black} WWM \cite{chen2026wwm} integrates CSI, three-dimensional point clouds, and user trajectories through a joint-embedding predictive architecture, learning electromagnetic environment-aware representations by predicting masked CSI or trajectory embeddings for downstream wireless tasks.}

{\color{black}Existing wireless foundation models primarily learn transferable representations for downstream sensing and communication tasks, rather than explicitly modeling the joint evolution of the physical environment and wireless propagation. WiFo-MiWorld extends the shared--specific representation learning principle of WiFo-MiSAC by incorporating sequence-level temporal predictive supervision. The resulting predictive representation bridges wireless foundation model priors and pre-trained visual dynamics, enabling explicit prediction of shared future world states. Such states not only support environment-aware channel prediction but also enable future scene generation and embodied trajectory planning within a unified world modeling framework.}



\section{System Model and Problem Formulation}

\subsection{System Model}

We consider a connected vehicle equipped with a camera and a single communication antenna, served by a base station (BS) over a multiple-input single-output orthogonal frequency-division multiplexing (MISO--OFDM) link. The BS employs either a uniform linear
array (ULA) or a uniform planar array (UPA), with the antenna size denoted by $N$, and the link occupies $K$ subcarriers. At physical time $\tau$, the camera observes an RGB image
$\mathbf I(\tau)\in\mathbb R^{3\times H_I\times W_I}$,
while the vehicle position is denoted by
$\mathbf p(\tau)\in\mathbb R^{d_p}$.
For ego-trajectory planning, positions within each prediction window are represented in a local coordinate frame anchored at the forecast origin.

Following the classical cluster-based multipath model, the downlink channel on subcarrier $k$ is expressed as
\begin{equation}
\mathbf h(\tau,f_k)
=
\sum_{c=1}^{N_c}
\sum_{p=1}^{P_c}
\alpha_{c,p}(\tau)
e^{-j2\pi(f_k-f_c)\tau_{c,p}(\tau)}
\mathbf a\!\left(
\theta_{c,p}(\tau),
\phi_{c,p}(\tau)
\right),
\label{eq:channel_model}
\end{equation}
where $N_c$ and $P_c$ denote the numbers of clusters and paths in the $c$th cluster, respectively. The complex coefficient $\alpha_{c,p}$, propagation delay $\tau_{c,p}$, and departure angles $(\theta_{c,p},\phi_{c,p})$ vary with vehicle motion and changes in the surrounding scatterers, and $\mathbf a(\cdot)\in\mathbb C^N$ denotes the array steering vector. Stacking the channels over all subcarriers gives
\begin{equation}
\mathbf H(\tau)
=
[\mathbf h(\tau,f_1),\ldots,\mathbf h(\tau,f_K)]
\in\mathbb C^{N\times K},
\label{eq:csi_matrix}
\end{equation}
and the available channel estimate is denoted by
$\mathbf H^{\rm obs}(\tau)$.


\subsection{Problem Formulation}
A fundamental distinction between a world model and conventional task-specific predictors is that the model does not directly learn individual input-output mappings. Instead, it first predicts an intermediate future world state that captures how the environment evolves beyond the current observation horizon. Such a predictive state can then serve as a common prior for different downstream tasks, including future observation generation, physical state prediction, and embodied action planning.

In WiFo-MiWorld, the latent future state represents the predicted evolution of both the physical environment and wireless propagation dynamics. Different task heads can exploit this shared predictive representation to infer task-specific future outcomes. Therefore, the downstream tasks considered below are not independent prediction objectives, but different evaluations of whether the learned world state contains sufficient information for future perception and decision-making.

We consider three downstream tasks that characterize different aspects of future evolution and embodied decision-making in the connected vehicular environment: channel prediction, RGB prediction, and ego-trajectory planning, indexed by $\mathcal Q=\{H,I,\mathrm{plan}\}$.
For each task $q\in\mathcal Q$, let $\Delta_q$, $P_q$, and $L_q$ denote the sampling interval, observation length, and prediction horizon, respectively. A prediction is issued at physical time $\tau$, and only observations available no later than $\tau$ are used. Although the three tasks differ substantially in data structure and temporal resolution, they are driven by common environmental factors such as vehicle motion, scene geometry, and blockage evolution.

\emph{1) Channel prediction:}
We consider both temporal-domain and frequency-domain channel prediction. 
For temporal prediction, given $P_H$ historical channel observations, the predictor estimates the subsequent $L_H$ channel states:
\begin{subequations}
\begin{align}
\mathbf X_{\tau,\mathrm{tm}}^H
&=
[
\mathbf H^{\rm obs}(\tau-(P_H-1)\Delta_H),
\ldots,
\mathbf H^{\rm obs}(\tau)
],
\\
\mathbf Y_{\tau,\mathrm{tm}}^H
&=
[
\mathbf H(\tau+\Delta_H),
\ldots,
\mathbf H(\tau+L_H\Delta_H)
].
\end{align}
\label{eq:channel_temporal_task}
\end{subequations}
Accordingly,
$\mathbf X_{\tau,\mathrm{tm}}^H\in\mathbb C^{P_H\times N\times K}$
and
$\mathbf Y_{\tau,\mathrm{tm}}^H\in\mathbb C^{L_H\times N\times K}$.

For frequency-domain prediction, given the channel observations over the first $K_{\rm in}$ subcarriers, the predictor estimates the subsequent $P_F$ subcarriers:
\begin{subequations}
\begin{align}
\mathbf X_{\tau,\mathrm{fr}}^H
&=
[
\mathbf h^{\rm obs}(\tau,f_1),
\ldots,
\mathbf h^{\rm obs}(\tau,f_{K_{\rm in}})
],
\\
\mathbf Y_{\tau,\mathrm{fr}}^H
&=
[
\mathbf h(\tau,f_{K_{\rm in}+1}),
\ldots,
\mathbf h(\tau,f_{K_{\rm in}+P_F})
].
\end{align}
\end{subequations}

Temporal prediction extrapolates future channel states from historical CSI, whereas frequency-domain prediction extrapolates unobserved subcarriers from the observed frequency band. In both cases, environmental observations describing motion, blockage, and scene geometry provide complementary information for predicting channel variation.

\emph{2) RGB prediction:}
Given $P_I$ historical camera frames, the model predicts the subsequent $L_I$ frames:
\begin{subequations}
\begin{align}
\mathbf X_\tau^I
&=
[
\mathbf I(\tau-(P_I-1)\Delta_I),
\ldots,
\mathbf I(\tau)
],
\\
\mathbf Y_\tau^I
&=
[
\mathbf I(\tau+\Delta_I),
\ldots,
\mathbf I(\tau+L_I\Delta_I)
].
\end{align}
\label{eq:rgb_task}
\end{subequations}
The corresponding tensors satisfy
\begin{equation}
\mathbf X_\tau^I
\in
\mathbb R^{P_I\times 3\times H_I\times W_I},
\qquad
\mathbf Y_\tau^I
\in
\mathbb R^{L_I\times 3\times H_I\times W_I}.
\end{equation}
Unlike image reconstruction, RGB prediction requires extrapolating unobserved scene evolution, including changes in object position, scene geometry, and ego viewpoint, while maintaining temporal consistency. Visual motion cues can become uncertain for distant, partially occluded, or weakly observed objects. Since wireless propagation is also affected by the geometry and motion of surrounding objects, CSI provides a complementary observation of environmental variation that can assist future visual-state prediction.

\emph{3) Ego-trajectory planning:} 
Beyond predicting future observations, a world model should provide actionable future states that can support embodied decision-making. Therefore, we further consider ego-trajectory planning as a downstream task, where the model predicts the future motion of the ego vehicle conditioned on the observed multimodal history and the learned predictive world representation.

Specifically, the planning output is represented as a sequence of future ego waypoints rather than low-level vehicle control signals. This design follows the common practice in autonomous driving, where trajectory is regarded as a vehicle-independent action representation \cite{zheng2024occworld}. Although the ultimate objective of autonomous driving is to generate executable commands such as throttle, steering, and braking, the mapping from these commands to vehicle motion depends heavily on vehicle dynamics, hardware configurations, and controller designs. Therefore, modern autonomous driving systems typically decouple high-level trajectory planning from low-level control and assume a dedicated controller to track the planned trajectory.

Accordingly, we define the future ego trajectory as the action generated by the world model. Given historical ego motions and multimodal observations up to time $\tau$, the planner predicts a sequence of future ego positions:
\begin{equation}
\mathbf{Y}^{traj}_{\tau}
=
[\mathbf p(\tau+\Delta_{traj}),...,
\mathbf p(\tau+L_{traj}\Delta_{traj})].
\end{equation}

Unlike RGB and wireless channel prediction, which characterize the evolution of the external world and physical propagation states, trajectory planning evaluates whether the learned world representation can support future-oriented decision making. A successful planner requires not only understanding the current scene, but also anticipating how surrounding agents, road structures, and environmental conditions will evolve. {\color{black}Therefore, ego-trajectory generation evaluates whether the learned predictive world state can be translated into future motion plans consistent with reference trajectories.}

\section{Method}

\subsection{Motivation and Overview}

RGB and CSI provide complementary observations of the same dynamic environment, while existing pre-trained models capture different parts of the knowledge required for its prediction. A visual world model provides a strong prior for scene dynamics, but its observation space is inherently image-centric and does not represent wireless propagation. In contrast, a wireless foundation model provides transferable representations of heterogeneous CSI and sensing--communication correlations, but does not by itself model the joint evolution of visual scenes, wireless channels, and ego motion. The central problem is therefore to transfer these representation and dynamics priors into a common predictive state space, rather than simply combining two pre-trained models.

\begin{figure*}[t]
\centering
\includegraphics[width=\textwidth]{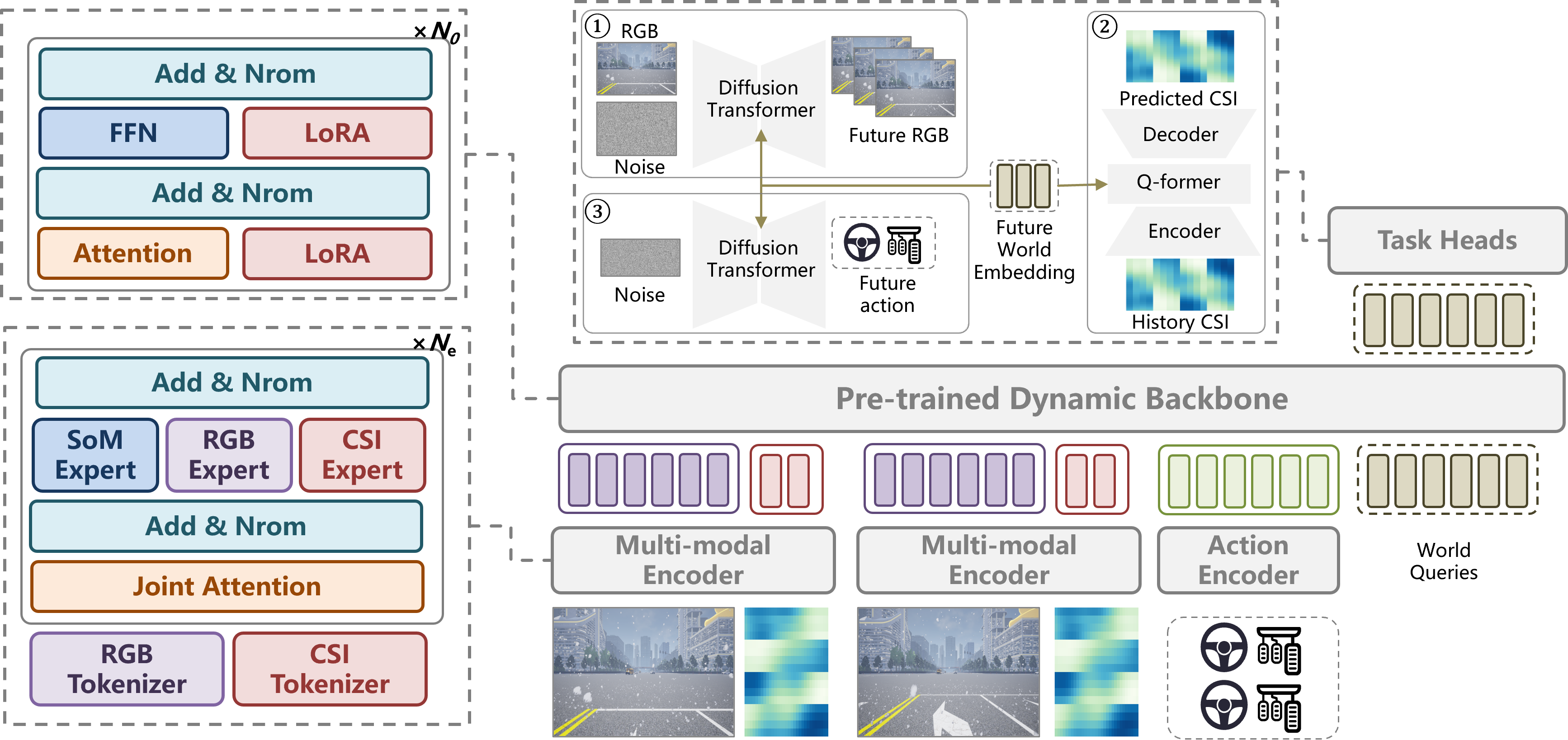}
\caption{An illustration of the overall network architecture of WiFo-MiWorld.}
\label{fig:architecture}
\end{figure*}

Based on this observation, WiFo-MiWorld performs two consecutive adaptations. First, synchronized RGB and CSI are mapped into a shared world-state representation while retaining modality-specific structures. Second, the pre-trained transition dynamics are adapted to this multimodal state through low-rank updates, allowing wireless information to participate in future-state prediction without full-parameter retraining. The resulting world states provide predictive context for future observation generation, wireless evolution modeling, and embodied action planning. 
Rather than serving as task-specific features, these predicted states provide an anticipatory representation of future conditions from which different task outputs can be derived. 
Fig.~\ref{fig:architecture} illustrates the overall framework.


\subsection{Multimodal Observation Representation}

Let $\mathcal M=\{I,H\}$ denote the RGB and CSI modalities. At scene timestamp $\tau_t=t\Delta_s$, the synchronized observations are $\mathbf I_t=\mathbf I(\tau_t)\in\mathbb R^{3\times H_I\times W_I}$ and $\mathbf H_t^{\rm obs}=\mathbf H^{\rm obs}(\tau_t)\in\mathbb C^{N\times K}$. The complex CSI is first converted into a real-valued tensor,
\begin{equation}
\mathbf O_t^H=
\operatorname{stack}\!\left(
\Re(\mathbf H_t^{\rm obs}),
\Im(\mathbf H_t^{\rm obs})
\right),
\qquad
\mathbf O_t^I=\mathbf I_t.
\label{eq:modality_inputs}
\end{equation}
RGB and CSI are then partitioned into non-overlapping two-dimensional patches of size $p_I^h\times p_I^w$ and $p_H^a\times p_H^f$, respectively. Their token numbers are
\begin{equation}
M_I=\frac{H_IW_I}{p_I^hp_I^w},
\qquad
M_H=\frac{NK}{p_H^ap_H^f}.
\label{eq:patch_counts}
\end{equation}
For each modality $m\in\mathcal M$, a modality-specific projection embeds the flattened patch $\mathbf o_{t,i}^m$ into the common $d$-dimensional token space,
\begin{equation}
\mathbf z_{t,i}^m
=
\mathbf W_{\rm tok}^m\mathbf o_{t,i}^m
+\mathbf b_{\rm tok}^m,
\qquad i=1,\ldots,M_m.
\label{eq:token_embedding}
\end{equation}
Spatial, temporal, and modality embeddings are subsequently added to retain patch location, observation time, and modality identity. The patch-based formulation allows different antenna and subcarrier configurations to be represented by different token lengths while maintaining a common feature dimension. Invalid padded positions are excluded from both attention and reconstruction.

The encoded RGB and CSI tokens are concatenated and processed by $N_e$ Transformer blocks. Standard multi-head self-attention is applied over the joint sequence so that interactions are established at the token level rather than only after independent modality encoding. To preserve modality-dependent structures while sharing environmental information, the feed-forward branch follows the shared--specific representation principle in \cite{liu2026wifomisac}. For block $b$ and modality $m$, the residual update is
\begin{subequations}
\begin{align}
\widetilde{\mathbf R}_b
&=
\operatorname{Norm}\!\left(
\mathbf R_{b-1}
+\operatorname{MSA}_b(\mathbf R_{b-1})
\right),\\
\mathbf R_b^m
&=
\operatorname{Norm}\!\left(
\widetilde{\mathbf R}_b^m
+E_b^{\rm s}(\widetilde{\mathbf R}_b^m)
+E_b^m(\widetilde{\mathbf R}_b^m)
\right),
\end{align}
\label{eq:encoder_block}
\end{subequations}
where $E_b^{\rm s}$ is the SoM expert and $E_b^m$ is the modality-specific expert. The SoM pathway captures environmental factors jointly reflected in vision and propagation, whereas the modality-specific pathways retain appearance- and channel-dependent characteristics. After the final block, the encoder outputs $\mathbf Z_k^I\in\mathbb R^{M_I\times d}$ and $\mathbf Z_k^H\in\mathbb R^{M_H\times d}$ for each observed scene timestamp $k$.

To interface the multimodal representation with the dynamics model, modality-specific linear projections map the encoder outputs to the backbone feature dimension $d_w$:
\begin{equation}
\mathbf X_k
=
[
\mathcal P_I(\mathbf Z_k^I);
\mathcal P_H(\mathbf Z_k^H)
]
\in
\mathbb R^{(M_I+M_H)\times d_w},
\label{eq:backbone_interface}
\end{equation}
where $\mathcal P_I$ and $\mathcal P_H$ are learnable linear projections for RGB and CSI, respectively. Let $\mathbf U_k^a$ denote the encoded historical action and ego-motion tokens. Given the observation and action histories, the world-model backbone predicts
\begin{equation}
\widehat{\mathbf S}_{t+1:t+L}
=
F_{\theta_0+\Delta\theta}
\!\left(
\mathbf X_{t-P+1:t},
\mathbf U_{t-P+1:t}^a,
\mathbf Q_w
\right),
\label{eq:world}
\end{equation}
where $\theta_0$ denotes the pre-trained dynamics parameters, $\Delta\theta$ denotes their low-rank updates, and $\mathbf Q_w\in\mathbb R^{LM_w\times d_w}$ contains learnable world queries. Accordingly, $\widehat{\mathbf S}_{t+1:t+L}\in\mathbb R^{L\times M_w\times d_w}$ represents the predicted latent environmental state over the next $L$ scene steps.

\subsection{Two-Stage Adaptation}

\begin{figure*}[t]
\centering
\includegraphics[width=0.9\textwidth]{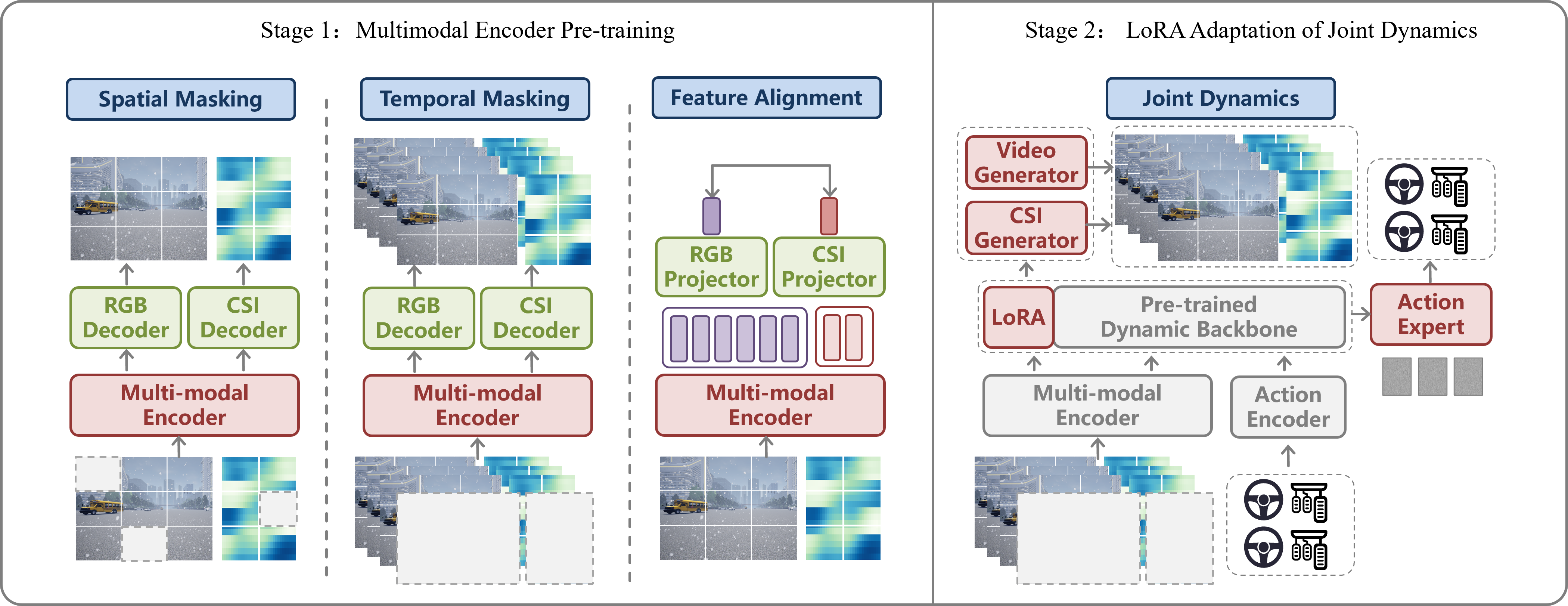}
\caption{An illustration of the two-stage training strategy of WiFo-MiWorld.}
\label{fig:pretrain1}
\end{figure*}

The two-stage training strategy is designed according to the two mismatches identified above. As illustrated in Fig.~\ref{fig:pretrain1}, stage~1 focuses on the observation space and learns a predictive RGB--CSI representation before modifying the inherited dynamics. Stage~2 adapts the transition model to the learned multimodal state using parameter-efficient updates. This progressive optimization prevents the dynamics backbone from being forced to simultaneously absorb a new input distribution and learn new transition behavior from limited multimodal sequences.

\emph{1) Multimodal representation pre-training:}
Stage~1 combines spatial masked reconstruction, temporal masked reconstruction, and bidirectional cross-modal alignment. For modality $m$ and masking strategy $r\in\{\mathrm{sp},\mathrm{tm}\}$, let $\mathcal S_r^m$ denote the masked patches. For spatial masking, patch tokens are sampled uniformly at random from each observed RGB--CSI frame with masking ratio $\rho_{\rm sp}$, encouraging the encoder to recover missing local structure from intra-modal and cross-modal context. Temporal masking is sequence-wise: given $P_{\rm tm}$ synchronized historical scene steps, all patch tokens from the subsequent $L_{\rm tm}$ scene steps are withheld as targets, requiring the observed history to encode predictive information about both scene and propagation evolution. Lightweight modality-specific decoders reconstruct the masked targets, and the reconstruction objective is
\begin{equation}
\mathcal L_r
=
\mathbb E\!\left[
\sum_{m\in\mathcal M}
\sum_{(k,i)\in\mathcal S_r^m}
\left\|
\widehat{\mathbf o}_{r,k,i}^m
-\mathbf o_{k,i}^m
\right\|_2^2
\right].
\label{eq:masked_pretraining}
\end{equation}

Masked reconstruction alone preserves modality structure but does not explicitly encourage paired RGB and CSI observations to describe a consistent environment. We therefore introduce bidirectional contrastive alignment. Let $\overline{\mathbf z}_i^I$ and $\overline{\mathbf z}_i^H$ denote the normalized pooled representations of the $i$th synchronized pair after modality-specific projection, and define
\begin{equation}
s_{ij}
=
\frac{
(\overline{\mathbf z}_i^H)^\top
\overline{\mathbf z}_j^I
}{
\tau_{\rm cl}
}.
\end{equation}
For a training batch of size $B_{\rm tr}$, the two directional losses and their symmetric combination are
\begin{subequations}
\begin{align}
\mathcal L_{H\rightarrow I}
&=
-\frac{1}{B_{\rm tr}}
\sum_{i=1}^{B_{\rm tr}}
\log
\frac{
\exp(s_{ii})
}{
\sum_{j=1}^{B_{\rm tr}}\exp(s_{ij})
},
\\
\mathcal L_{I\rightarrow H}
&=
-\frac{1}{B_{\rm tr}}
\sum_{i=1}^{B_{\rm tr}}
\log
\frac{
\exp(s_{ii})
}{
\sum_{j=1}^{B_{\rm tr}}\exp(s_{ji})
},
\\
\mathcal L_{\rm align}
&=
\frac{1}{2}
\left(
\mathcal L_{H\rightarrow I}
+
\mathcal L_{I\rightarrow H}
\right).
\end{align}
\label{eq:alignment}
\end{subequations}

The Stage~1 objective is
\begin{equation}
\mathcal L_{\rm pre}
=
\lambda_{\rm sp}\mathcal L_{\rm sp}
+\lambda_{\rm tm}\mathcal L_{\rm tm}
+\lambda_{\rm align}\mathcal L_{\rm align}.
\label{eq:pretrain}
\end{equation}

This stage learns an observation representation that jointly retains modality structure, temporal predictability, and cross-modal correspondence, while the dynamics backbone remains frozen.

\emph{2) Joint dynamics adaptation:}
After the multimodal state has been established, Stage~2 adapts the pre-trained transition function to sensing--communication dynamics. Rather than fully updating the backbone, LoRA is inserted into its attention and feed-forward projections \cite{hu2022lora}. For a pre-trained matrix $\mathbf W_0\in\mathbb R^{d_{\rm out}\times d_{\rm in}}$,
\begin{equation}
\mathbf W
=
\mathbf W_0+\frac{\alpha}{r}\mathbf B\mathbf A,
\qquad
\mathbf A\in\mathbb R^{r\times d_{\rm in}},
\quad
\mathbf B\in\mathbb R^{d_{\rm out}\times r},
\label{eq:lora}
\end{equation}
where $r$ and $\alpha$ denote the LoRA rank and scaling coefficient. {\color{black}The Stage~1 WFM encoder and original dynamics parameters remain frozen, while the multimodal interface projections, world queries, task-specific modules, and LoRA factors are updated.} Let $\mathcal Q=\{I,H,\mathrm{plan}\}$ denote the downstream task set. The adaptation objective is
\begin{equation}
\mathcal L_{\rm adapt}
=
\sum_{q\in\mathcal Q}\mu_q\mathcal L_q,
\label{eq:adapt}
\end{equation}
where $\mu_q$ balances the task losses. In this way, the pre-trained dynamics are retained as the dominant transition prior, while only a low-dimensional update is learned to account for the additional wireless state and multimodal interactions.

\vspace{-1em}

\subsection{Task-Specific Prediction Heads}

The predicted world state is shared across tasks, while each task employs a lightweight prediction head to accommodate its own output structure and temporal resolution. For task $q\in\mathcal Q$, the prediction can be written compactly as
\begin{equation}
\widehat{\mathbf Y}_\tau^q
=
D_{\eta_q}\!\left(
\mathbf X_\tau^q,
\mathbf C_\tau^q
\right),
\qquad
\mathbf C_\tau^q
=
J_q\!\left(
\widehat{\mathbf S}_{t+1:t+L}
\right),
\label{eq:task_head}
\end{equation}
where $\mathbf C_\tau^q$ denotes the task-specific condition extracted from the predicted world state.

{\color{black}$J_I(\cdot)$ and $J_H(\cdot)$ are independent learnable linear projections of the predicted world tokens, while $J_{\rm plan}(\cdot)$ uses a Q-Former to extract a compact trajectory condition.}

{\color{black}For channel prediction, the CSI prediction head adopts the three-dimensional masked autoencoder architecture of WiFo \cite{liu2024wifo}. Let $\mathbf G_\tau^H$ denote the encoded visible CSI tokens, from which $\mathbf Q_H$ is constructed by inserting learnable mask tokens at the prediction positions. A Q-Former \cite{li2023blip2} performs cross-attention using $\mathbf Q_H$ as the query sequence and $\mathbf C_\tau^H$ as the key and value sequences, thereby incorporating the predicted world-state information while preserving the CSI token layout for subsequent decoding:}
{\color{black}\begin{equation}
\begin{aligned}
\mathbf B_\tau^H&=Q_{\eta_H}(
\mathbf Q_H,\mathbf C_\tau^H),\\
\widehat{\mathbf Y}_\tau^H&=
D_{\eta_H}^{\rm csi}(
\mathbf G_\tau^H,\mathbf B_\tau^H).
\end{aligned}
\label{eq:csi_head}
\end{equation}}
{\color{black}To accommodate the disparate temporal resolutions of sensing and communication modalities, we decouple scene-level dynamics modeling from fine-grained channel prediction. The slow branch characterizes the evolution of the propagation environment, while the fast branch tracks short-term channel variations from recent CSI observations. The cross-attention mechanism in \eqref{eq:csi_head} integrates these complementary temporal representations, enabling high-rate channel prediction informed by anticipated environmental evolution.}

The channel predictor is trained using the normalized mean-square error (NMSE):
\begin{equation}
\mathcal L_H
=
\mathbb E\!\left[
\frac{
\left\|
\widehat{\mathbf Y}_\tau^H-\mathbf Y_\tau^H
\right\|_F^2
}{
\left\|
\mathbf Y_\tau^H
\right\|_F^2
}
\right].
\label{eq:csi_training_loss}
\end{equation}

For RGB prediction and ego-trajectory planning, the task-specific objectives follow
the corresponding conditional generation formulations. Specifically, {\color{black}the RGB prediction head employs a conditional latent U-Net with spatiotemporal attention to incorporate the predicted world state into video denoising \cite{zhou2026drivedreamerpolicy}.} The diffusion objective is
\begin{equation}
\mathcal L_I
=
\mathbb E_{t,\epsilon}
\left[
\left\|
\epsilon-
\epsilon_{\eta_I}
\left(
\mathbf Y_{\tau}^{I,t},
t,
\mathbf C_{\tau}^{I}
\right)
\right\|_2^2
\right],
\label{eq:rgb_training_loss}
\end{equation}
where $\mathbf Y_{\tau}^{I,t}$ denotes the noisy future RGB latent at diffusion step
$t$, and $\epsilon$ is the sampled Gaussian noise. The predicted world condition
$\mathbf C_{\tau}^{I}$ provides future environmental information for the denoising
process.

For ego-trajectory planning, {\color{black}a diffusion Transformer (DiT) conditioned on the extracted world tokens generates future trajectories via flow matching, following the world-conditioned action-generation principle in WA-JEPA \cite{wang2026wajepa}. A linear output projection maps the generated representation to local-frame waypoint coordinates.} The planning loss is
\begin{equation}
\mathcal L_{\rm plan}
=
\mathbb E_{s,\mathbf y_s}
\left[
\left\|
v_{\eta_{\rm plan}}
\left(
\mathbf y_s,s,\mathbf C_{\tau}^{\rm plan}
\right)
-
\mathbf u_s
\right\|_2^2
\right],
\label{eq:planning_training_loss}
\end{equation}
where $\mathbf y_s$ represents the interpolated trajectory state at flow time $s$,
and $\mathbf u_s$ denotes the corresponding target velocity field. The predicted
world condition $\mathbf C_{\tau}^{\rm plan}$ guides the generation of future ego
motions from the learned environmental dynamics.

Accordingly, the overall task adaptation objective in Eq.~(19) combines the three
task losses:
\begin{equation}
\mathcal L_{\rm adapt}
=
\mu_I\mathcal L_I
+
\mu_H\mathcal L_H
+
\mu_{\rm plan}\mathcal L_{\rm plan}.
\end{equation}

\begin{table}[t]
\centering
\caption{{\color{black}Overview of dataset configurations and data splits.}}
\label{tab:dataset_config}
\footnotesize
\setlength{\tabcolsep}{2pt}
\renewcommand{\arraystretch}{1.2}
{\color{black}
\begin{tabular*}{\columnwidth}{@{\extracolsep{\fill}}ccccccc@{}}
\toprule
Domain & Dataset & $N$ & $K$ & \shortstack{Bandwidth\\(MHz)} & \shortstack{Vehicle speed\\(km/h)} & Illumination\\
\midrule
\multirow{8}{*}{\shortstack{Pre-train set\\ (full shot)}}
& D1 & 16 & 32 & 5.76 & 56.1--80.0 & Daytime\\
& D2 & 16 & 32 & 5.76 & 1.5--75.5 & Daytime\\
& D3 & 8 & 64 & 11.52 & 0.0--84.2 & Daytime\\
& D4 & 16 & 64 & 11.52 & 9.0--66.9 & Daytime\\
& D5 & 16 & 64 & 11.52 & 41.3--80.0 & Daytime\\
& D6 & 4 & 64 & 11.52 & 14.1--75.5 & Daytime\\
& D7 & 16 & 32 & 5.76 & 23.2--84.2 & Daytime\\
& D8 & 16 & 32 & 5.76 & 50.8--66.9 & Daytime\\
\midrule
\multirow{2}{*}{\shortstack{Generalization set\\ (zero shot)}}
& D9 & 128 & 64 & 11.52 & 8.0--69.2 & Daytime\\
& D10 & 16 & 32 & 5.76 & 49.3--64.7 & Nighttime\\
\bottomrule
\end{tabular*}}
\end{table}

\section{Numerical Simulations}

In this section, we first present the simulation setup and implementation details, including the dataset, comparison schemes, network configuration, and evaluation metrics. We then evaluate WiFo-MiWorld from several complementary aspects. The downstream-task experiments examine whether a general sensing--communication world representation benefits visual prediction, channel prediction, and ego-trajectory planning. Few-shot experiments evaluate adaptation under scene and illumination shifts. We further investigate the portability of the proposed adaptation across different dynamics backbones, conduct ablation experiments to verify the effectiveness of the main design components, and finally report parameter and inference costs.

\subsection{Simulation Setup}
\label{sec:experimental_setup}

\emph{1) Dataset and task settings:}
{\color{black}We construct the multimodal sequence dataset from SynthSoM \cite{cheng2025synthsom} using eight source-domain datasets (D1--D8) collected along eight distinct vehicle routes in the Suburban Fork scenario. Each dataset contains 12,000 synchronized RGB--CSI frame pairs, with a carrier frequency of 5.9~GHz. The source datasets use different combinations of antenna size, subcarrier number, bandwidth, and vehicle speed, as detailed in Table~\ref{tab:dataset_config}. Within each source dataset, non-overlapping trajectory windows are assigned to the training, validation, and test subsets with a ratio of $9{:}1{:}2$. The two generalization datasets (D9 and D10) are collected along new vehicle routes and reserved for the generalization experiments.}

Two temporal resolutions are used to characterize the different evolution rates of the physical scene and wireless channel. RGB frames and coarse-grained CSI are sampled at $\Delta_s=\Delta_{\rm traj}=0.5$~s and form the synchronized scene-level observation sequence used by the world model. For channel prediction, a fine-grained CSI stream is additionally sampled at $\Delta_H=1$~ms. Each fine-grained sample contains $T=16$ channel snapshots. For temporal channel prediction, the first $P_H=8$ snapshots are used as historical observations and the subsequent $L_H=8$ snapshots are used as prediction targets. Frequency-domain prediction is performed within the temporally held-out prediction interval. The world-model branch receives only historical CSI preceding this interval and has no access to the CSI at the target timestamps. Thus, the scene-level sequence captures the slower evolution of geometry, motion, and blockage, whereas the fine-grained CSI sequence preserves short-term propagation dynamics.

Three downstream tasks are considered. For RGB prediction, $P_I=3$ historical frames are used to predict $L_I=5$ future frames. Channel prediction is evaluated in both temporal- and frequency-domain settings, with $P_H=L_H=8$ for temporal prediction. For frequency-domain prediction, the first 50\% of the subcarriers (\(K/2\)) are used to predict the remaining 50\%, where the actual number of subcarriers varies with the dynamically configured \(K\). For ego-trajectory planning, three historical ego states are used together with the scene observations to generate the subsequent five waypoints as future ego actions. All input observations are restricted to timestamps no later than the corresponding forecast origin.

\emph{2) Baselines:}
We compare WiFo-MiWorld with representative baselines according to the output task. For RGB prediction, \emph{Repeat Last} provides a persistence reference, the video-diffusion model \cite{ho2022video} represents task-specific generative modeling, and WA-JEPA \cite{wang2026wajepa} represents a pre-trained visual world model. For channel prediction, linear extrapolation is included as a low-complexity model-based reference, while WiFo \cite{liu2024wifo} represents a pre-trained wireless foundation model. We also equip WA-JEPA with the same RGB+CSI observations to distinguish the benefit of the proposed representation and adaptation strategy from the benefit of merely providing additional modalities. {\color{black}We additionally evaluate CNN-GRU \cite{vuckovic2024cnn_gru} and LLM-MM \cite{lei2026llmmm} as multimodal CSI prediction baselines. We also evaluate a world-state-only variant that predicts CSI from the scene-level world state without fine-grained CSI inputs.} For ego-trajectory planning, we compare with Repeat Last, TransFuser \cite{prakash2021transfuser}, and WA-JEPA. In the backbone-transfer experiment, VaViM-S and VaViM-L \cite{bartoccioni2025vavim} are further included to cover dynamics models of different capacities. Unless otherwise specified, all learning-based comparisons use the same observation windows, prediction targets, image resolution, and CSI noise realizations.

\emph{3) Network and training parameters:}
The multimodal encoder contains 12 Transformer blocks with feature dimension $d=768$. The CSI and RGB patch sizes are $(4,4)$ and $(14,14)$, respectively. {\color{black}The dynamics backbone uses $d_w=768$, $L=5$, and $M_w=128$, yielding $LM_w=640$ learnable world queries. The RGB and CSI conditions each have size $640\times768$, while the planning Q-Former uses five queries to produce a $5\times768$ condition.}

{\color{black}The CSI prediction head uses $1\times4\times4$ time--antenna--subcarrier patches, each containing 32 real-valued elements and embedded into 192-dimensional tokens. Its encoder and decoder contain six and four Transformer blocks, respectively, each with six attention heads and a feed-forward width of 768. The CSI-fusion Q-Former independently projects both inputs to 768 dimensions, applies two cross-attention layers, and projects the fused tokens back to 192 dimensions. The RGB U-Net has channel widths of 128, 256, and 512, with 1,000 diffusion steps for training and 50 sampling steps for inference. The trajectory DiT has four blocks with a hidden dimension of 768 and uses ten flow-matching integration steps at inference.}

During Stage~1, the spatial masking ratio is $\rho_{\rm sp}=0.85$, and temporal masked reconstruction uses $P_{\rm tm}=3$ historical and $L_{\rm tm}=5$ withheld scene steps. The loss weights are $\lambda_{\rm sp}=0.5$, $\lambda_{\rm tm}=0.5$, and $\lambda_{\rm align}=0.1$, with contrastive temperature $\tau_{\rm cl}=0.07$. In Stage~2, $\mu_I=\mu_H=\mu_{\rm plan}=1/3$, {\color{black}and LoRA uses rank $r=8$ and scaling coefficient $\alpha=16$.}

{\color{black}Stage~1 and Stage~2 are each trained for 250 epochs with a batch size of 8 using Adam ($\beta_1=0.9$, $\beta_2=0.999$), five warm-up epochs, and cosine annealing with a period of 100 epochs. The learning-rate ranges are $[5\times10^{-6},5\times10^{-5}]$ and $[1\times10^{-5},1\times10^{-4}]$ for Stage~1 and Stage~2, respectively. }

All training stages are conducted on a server equipped with four Intel Xeon Platinum 8358P CPUs, four NVIDIA RTX 4090 GPUs, and 188~GB of RAM.

\begin{table*}[t]
\centering
\vspace{-5mm}
\caption{RGB prediction at three future steps. Only means are shown for Repeat Last. PSNR is in dB. Lower FID and LPIPS and higher SSIM and PSNR are better. WiFo-MiWorld uses WA-JEPA as its dynamics backbone.}
\label{tab:rgb_prediction}
\footnotesize
\setlength{\tabcolsep}{2pt}
\renewcommand{\arraystretch}{1.12}
\resizebox{\linewidth}{!}{%
\begin{tabular}{@{}lcrrrrrrrrrrrr@{}}
\toprule
\multirow{2}{*}{Method}
& \multirow{2}{*}{Input}
& \multicolumn{4}{c}{Step 1}
& \multicolumn{4}{c}{Step 3}
& \multicolumn{4}{c}{Step 5} \\
\cmidrule(lr){3-6}
\cmidrule(lr){7-10}
\cmidrule(lr){11-14}
& & FID & SSIM & PSNR & LPIPS
& FID & SSIM & PSNR & LPIPS
& FID & SSIM & PSNR & LPIPS \\
\midrule
Repeat Last & RGB
& 10.14 & 0.63 & 16.34 & 0.09
& 37.63 & 0.54 & 14.47 & 0.14
& 66.18 & 0.48 & 13.39 & 0.21 \\

Video diffusion & RGB
& \revmeanstd{13.35}{5.12} & \revmeanstd{0.78}{0.08} & \revmeanstd{21.09}{3.32} & \revmeanstd{0.05}{0.02}
& \revmeanstd{15.76}{5.84} & \revmeanstd{0.73}{0.03} & \revmeanstd{19.08}{1.55} & \revmeanstd{0.07}{0.02}
& \revmeanstd{27.82}{10.60} & \revmeanstd{0.67}{0.04} & \revmeanstd{17.60}{1.08} & \revmeanstd{0.09}{0.02} \\

WA-JEPA & RGB
& \revmeanstd{14.74}{7.23} & \revmeanstd{0.86}{0.07} & \revmeanstd{25.40}{4.65} & \revmeanstd{0.03}{0.02}
& \revmeanstd{17.41}{8.43} & \revmeanstd{0.82}{0.08} & \revmeanstd{23.17}{4.40} & \revmeanstd{0.04}{0.03}
& \revmeanstd{28.98}{8.38} & \revmeanstd{0.79}{0.06} & \revmeanstd{21.71}{2.73} & \revmeanstd{0.06}{0.02} \\

WiFo-MiWorld & RGB
& \revmeanstd{9.46}{3.24} & \revmeanstd{0.88}{0.06} & \revmeanstd{27.03}{3.99} & \revmeanstd{\textbf{0.02}}{0.01}
& \revmeanstd{11.18}{3.42} & \revmeanstd{0.85}{0.05} & \revmeanstd{24.99}{3.22} & \revmeanstd{\textbf{0.03}}{0.01}
& \revmeanstd{22.69}{9.52} & \revmeanstd{0.79}{0.03} & \revmeanstd{22.54}{2.14} & \revmeanstd{0.05}{0.01} \\

WiFo-MiWorld & RGB+CSI
& \revmeanstd{\textbf{9.42}}{3.20} & \revmeanstd{\textbf{0.89}}{0.05} & \revmeanstd{\textbf{27.69}}{3.43} & \revmeanstd{\textbf{0.02}}{0.01}
& \revmeanstd{\textbf{10.88}}{3.33} & \revmeanstd{\textbf{0.87}}{0.04} & \revmeanstd{\textbf{25.95}}{2.18} & \revmeanstd{\textbf{0.03}}{0.01}
& \revmeanstd{\textbf{22.30}}{9.85} & \revmeanstd{\textbf{0.82}}{0.02} & \revmeanstd{\textbf{23.89}}{1.76} & \revmeanstd{\textbf{0.04}}{0.01} \\
\bottomrule
\end{tabular}
}
\end{table*}

\emph{4) Performance metrics:}
For RGB prediction, we adopt FID \cite{heusel2017fid}, LPIPS \cite{zhang2018lpips}, PSNR, and SSIM \cite{wang2004ssim}. FID and LPIPS measure distributional and perceptual discrepancies, respectively, whereas PSNR and SSIM evaluate image reconstruction quality. Lower FID and LPIPS and higher PSNR and SSIM indicate better performance.

For channel prediction, we use the NMSE, defined as
\begin{equation}
\mathrm{NMSE}
=
\frac{
\|\widehat{\mathbf H}-\mathbf H\|_F^2
}{
\|\mathbf H\|_F^2
},
\label{eq:nmse_metric}
\end{equation}
where $\widehat{\mathbf H}$ and $\mathbf H$ denote the predicted and ground-truth CSI, respectively. The reported NMSE values are converted to dB as $10\log_{10}(\mathrm{NMSE})$. Lower NMSE indicates more accurate channel prediction. We further evaluate the models under different input-CSI SNRs to examine robustness to noisy channel observations.

For ego-trajectory planning, we compute the root mean square error (RMSE) and mean absolute error (MAE) between predicted and reference waypoints in the local coordinate frame anchored at the forecast origin. We report both errors at each prediction step and their averages over the five steps. Lower RMSE and MAE indicate more accurate trajectory prediction.


\begin{figure*}[t]
\centering
\includegraphics[width=\textwidth]{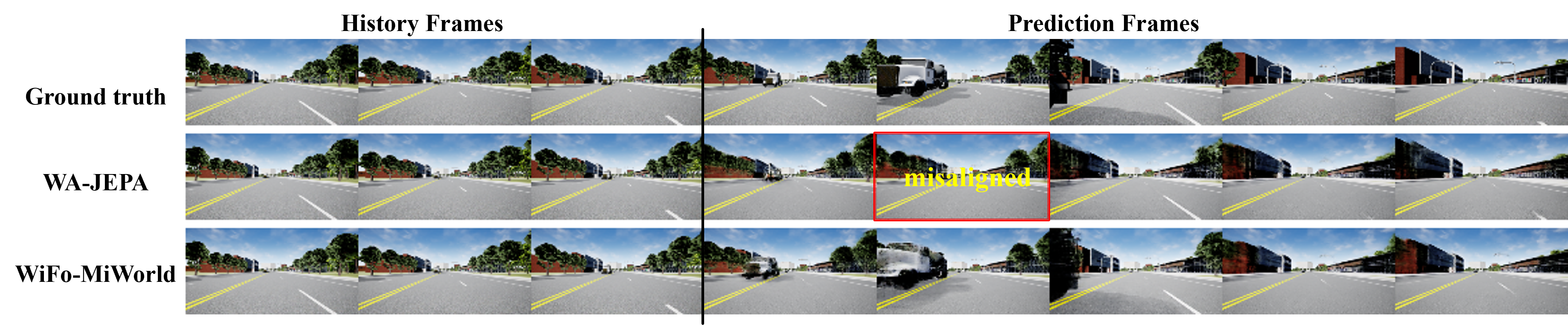}
\caption{{\color{black}Qualitative comparison of future RGB prediction. From top to bottom: ground truth, WA-JEPA, and WiFo-MiWorld. In the highlighted region, the distant vehicle is more closely aligned with the ground truth in the WiFo-MiWorld prediction.}}
\label{fig:rgb_visualization}
\end{figure*}

\subsection{Multi-task Performance Evaluation}
\label{sec:downstream_eval}

Tables~\ref{tab:rgb_prediction}--\ref{tab:trajectory_prediction} compare WiFo-MiWorld with the corresponding task-specific and pre-trained baselines. We report both multimodal and unimodal WiFo-MiWorld inference to examine the contribution of complementary observations and the transfer of multimodal knowledge to individual modalities. {\color{black}For each learned model, we first average the results of three independent training runs on each dataset. We then report the mean and, where shown, the standard deviation across the eight test subsets of D1--D8. For Repeat Last and linear extrapolation, we compute these statistics directly from the eight subset results.}

\emph{1) RGB prediction:}
Table~\ref{tab:rgb_prediction} shows that multimodal WiFo-MiWorld achieves the best or joint-best mean for each RGB metric at all three horizons. Its FID advantage over Repeat Last grows from 0.72 at step~1 to 43.88 at step~5. At step~5, multimodal WiFo-MiWorld decreases FID from 28.98 to 22.30 and increases PSNR from 21.71 to 23.89~dB compared with WA-JEPA. Moreover, the PSNR advantage of RGB+CSI over RGB-only WiFo-MiWorld increases from 0.66~dB at step~1 to 1.35~dB at step~5. {\color{black}This trend suggests that the additional CSI observations are particularly useful at the longer prediction horizons considered here.} RGB-only WiFo-MiWorld also outperforms WA-JEPA under the same input modality, indicating that the multimodal learning process improves the visual representation even when CSI is unavailable at inference.

{\color{black}Fig.~\ref{fig:rgb_visualization} provides a qualitative comparison between visual-only WA-JEPA and multimodal WiFo-MiWorld. In the highlighted region, the location of the distant vehicle predicted by WiFo-MiWorld is closer to the ground truth. Together with the RGB-only and RGB+CSI comparison in Table~\ref{tab:rgb_prediction}, this example suggests that wireless observations can complement visual information in future-scene prediction.}

\begin{table*}[t]
\centering
\vspace{-8mm}
\caption{Channel prediction NMSE (dB) at different input CSI SNRs. Lower values are better. Best values are bold.}
\label{tab:channel_prediction}
 
\footnotesize
\setlength{\tabcolsep}{2pt}
\renewcommand{\arraystretch}{1.12}
\begin{tabular*}{\textwidth}{@{\extracolsep{\fill}}lcrrrrrrrr@{}}
\toprule
\multirow{2}{*}{Method}
& \multirow{2}{*}{Input}
& \multicolumn{4}{c}{Time-domain prediction}
& \multicolumn{4}{c}{Frequency-domain prediction} \\
\cmidrule(lr){3-6}
\cmidrule(lr){7-10}
& & 5 dB & 10 dB & 15 dB & 20 dB
& 5 dB & 10 dB & 15 dB & 20 dB \\
\midrule
Extrapolation & CSI
& \revmeanstd{3.11}{4.56} & \revmeanstd{1.28}{6.43} & \revmeanstd{-0.09}{8.21} & \revmeanstd{-1.10}{9.72}
& \revmeanstd{4.35}{4.09} & \revmeanstd{4.01}{4.32} & \revmeanstd{3.89}{4.40} & \revmeanstd{3.85}{4.43} \\

WiFo & CSI
& \revmeanstd{-21.47}{4.21} & \revmeanstd{-22.54}{4.17} & \revmeanstd{-22.82}{4.15} & \revmeanstd{-22.92}{4.12}
& \revmeanstd{-24.38}{2.37} & \revmeanstd{-25.37}{2.17} & \revmeanstd{-25.63}{2.12} & \revmeanstd{-25.70}{2.11} \\

{\color{black}CNN-GRU} & {\color{black}RGB+CSI}
& \revmeanstd{{\color{black}-20.74}}{3.19} & \revmeanstd{{\color{black}-21.48}}{1.51} & \revmeanstd{{\color{black}-21.94}}{1.27} & \revmeanstd{{\color{black}-22.29}}{1.30}
& \revmeanstd{{\color{black}-17.06}}{1.83} & \revmeanstd{{\color{black}-17.47}}{1.76} & \revmeanstd{{\color{black}-17.91}}{1.73} & \revmeanstd{{\color{black}-18.22}}{1.71} \\

{\color{black}LLM-MM} & {\color{black}RGB+CSI}
& \revmeanstd{{\color{black}-22.29}}{4.50} & \revmeanstd{{\color{black}-22.41}}{4.61} & \revmeanstd{{\color{black}-22.84}}{4.62} & \revmeanstd{{\color{black}-23.45}}{4.62}
& \revmeanstd{{\color{black}-18.98}}{2.18} & \revmeanstd{{\color{black}-19.06}}{2.11} & \revmeanstd{{\color{black}-19.39}}{2.08} & \revmeanstd{{\color{black}-19.50}}{2.07} \\

WA-JEPA & RGB+CSI
& \revmeanstd{-22.18}{3.48} & \revmeanstd{-23.39}{3.33} & \revmeanstd{-23.73}{3.31} & \revmeanstd{-23.85}{3.29}
& \revmeanstd{-26.05}{1.48} & \revmeanstd{-27.18}{1.21} & \revmeanstd{-27.49}{1.17} & \revmeanstd{-27.57}{1.16} \\

{\color{black}World state only} & {\color{black}RGB+CSI}
& \revmeanstd{{\color{black}-4.48}}{0.45} & \revmeanstd{{\color{black}-7.99}}{0.45} & \revmeanstd{{\color{black}-10.80}}{0.45} & \revmeanstd{{\color{black}-12.95}}{0.45}
& \revmeanstd{{\color{black}-0.79}}{0.57} & \revmeanstd{{\color{black}-1.15}}{0.57} & \revmeanstd{{\color{black}-1.27}}{0.57} & \revmeanstd{{\color{black}-1.31}}{0.57} \\

WiFo-MiWorld & CSI
& \revmeanstd{-23.13}{5.23} & \revmeanstd{-24.38}{5.24} & \revmeanstd{-24.74}{5.26} & \revmeanstd{-24.87}{5.27}
& \revmeanstd{-26.11}{5.94} & \revmeanstd{-27.22}{6.23} & \revmeanstd{-27.54}{6.36} & \revmeanstd{-27.64}{6.41} \\

WiFo-MiWorld & RGB+CSI
& \revmeanstd{\textbf{-24.68}}{3.95} & \revmeanstd{\textbf{-26.04}}{3.60} & \revmeanstd{\textbf{-26.49}}{3.61} & \revmeanstd{\textbf{-26.62}}{3.59}
& \revmeanstd{\textbf{-27.74}}{1.97} & \revmeanstd{\textbf{-28.95}}{1.90} & \revmeanstd{\textbf{-29.31}}{1.94} & \revmeanstd{\textbf{-29.41}}{1.98} \\
\bottomrule
\end{tabular*}
 
\end{table*}

\emph{2) Channel prediction:}
Table~\ref{tab:channel_prediction} shows that multimodal WiFo-MiWorld achieves the lowest mean NMSE at every tested SNR in both prediction domains, outperforming WA-JEPA as well as CNN-GRU and LLM-MM. Averaged over the four SNR settings, WiFo-MiWorld improves over WA-JEPA with the same RGB+CSI inputs by 2.67~dB for temporal prediction and 1.78~dB for frequency-domain prediction. Introducing RGB further improves WiFo-MiWorld over its CSI-only variant by 1.68 and 1.73~dB on average, respectively, while the CSI-only variant improves over WiFo by 1.84 and 1.85~dB. {\color{black}At an input SNR of 20~dB, the mean time-domain NMSE is $-1.10$~dB for linear extrapolation, $-12.95$~dB for the world-state-only variant, and $-26.62$~dB for the full model. The 13.67~dB gap between the world-state-only variant and the full model highlights the importance of fine-grained CSI observations for high-rate prediction.}

{\color{black}To assess the computational efficiency of channel prediction, we compare the total FLOPs over the world-state prediction horizon of $L=5$ scene steps. While CNN-GRU and LLM-MM each require 157 full-network forward passes, WiFo-MiWorld performs world-state inference only once and invokes the CSI prediction head 157 times. The proposed slow--fast architecture thus reduces the total computational cost from 2467.29~GFLOPs for CNN-GRU and 2904.66~GFLOPs for LLM-MM to 997.10~GFLOPs, corresponding to reductions of 59.6\% and 65.7\%, respectively.}

\begin{table*}[t]
\centering
\caption{Ego-trajectory planning errors (m). The TransFuser baseline uses RGB inputs. Values are means $\pm$ standard deviations across the eight test subsets. The Avg. columns summarize the five-step averages for each subset. Lower values are better.}
\label{tab:trajectory_prediction}
 
\footnotesize
\setlength{\tabcolsep}{2pt}
\renewcommand{\arraystretch}{1.12}
\resizebox{\linewidth}{!}{%
\begin{tabular}{@{}lcrrrrrrrrrrrr@{}}
\toprule
\multirow{2}{*}{Method}
& \multirow{2}{*}{Input}
& \multicolumn{2}{c}{Step 1}
& \multicolumn{2}{c}{Step 2}
& \multicolumn{2}{c}{Step 3}
& \multicolumn{2}{c}{Step 4}
& \multicolumn{2}{c}{Step 5}
& \multicolumn{2}{c}{Avg.} \\
\cmidrule(lr){3-4}
\cmidrule(lr){5-6}
\cmidrule(lr){7-8}
\cmidrule(lr){9-10}
\cmidrule(lr){11-12}
\cmidrule(lr){13-14}
& & RMSE & MAE
& RMSE & MAE
& RMSE & MAE
& RMSE & MAE
& RMSE & MAE
& RMSE & MAE \\
\midrule
Repeat Last & RGB
& \revmeanstd{4.48}{1.95} & \revmeanstd{4.16}{1.85} & \revmeanstd{8.40}{4.29} & \revmeanstd{7.90}{4.05}
& \revmeanstd{12.33}{6.68} & \revmeanstd{11.63}{6.29} & \revmeanstd{16.19}{9.13} & \revmeanstd{15.31}{8.57}
& \revmeanstd{19.99}{11.64} & \revmeanstd{18.92}{10.91} & \revmeanstd{12.28}{6.74} & \revmeanstd{11.58}{6.33} \\

TransFuser & RGB
& \revmeanstd{4.49}{0.09} & \revmeanstd{3.72}{0.09} & \revmeanstd{5.14}{0.12} & \revmeanstd{3.56}{0.11}
& \revmeanstd{5.98}{0.16} & \revmeanstd{4.22}{0.13} & \revmeanstd{6.84}{0.19} & \revmeanstd{4.52}{0.16}
& \revmeanstd{7.19}{0.25} & \revmeanstd{5.15}{0.24} & \revmeanstd{5.93}{0.14} & \revmeanstd{4.23}{0.11} \\

WA-JEPA & RGB
& \revmeanstd{3.06}{0.95} & \revmeanstd{2.42}{0.34} & \revmeanstd{4.01}{1.28} & \revmeanstd{2.45}{0.40}
& \revmeanstd{4.88}{1.57} & \revmeanstd{2.92}{0.46} & \revmeanstd{5.63}{1.81} & \revmeanstd{3.32}{0.53}
& \revmeanstd{6.17}{1.70} & \revmeanstd{3.73}{0.55} & \revmeanstd{4.75}{1.42} & \revmeanstd{2.97}{0.45} \\

WiFo-MiWorld & RGB
& \revmeanstd{2.84}{1.23} & \revmeanstd{2.10}{0.96} & \revmeanstd{3.29}{1.51} & \revmeanstd{2.25}{1.11}
& \revmeanstd{4.01}{1.84} & \revmeanstd{2.67}{1.41} & \revmeanstd{4.66}{2.26} & \revmeanstd{2.95}{1.53}
& \revmeanstd{5.26}{2.42} & \revmeanstd{3.31}{1.53} & \revmeanstd{4.01}{1.83} & \revmeanstd{2.66}{1.29} \\

WiFo-MiWorld & RGB+CSI
& \revmeanstd{\textbf{1.42}}{0.44} & \revmeanstd{\textbf{1.39}}{0.45} & \revmeanstd{\textbf{1.47}}{0.45} & \revmeanstd{\textbf{1.41}}{0.47}
& \revmeanstd{\textbf{1.55}}{0.61} & \revmeanstd{\textbf{1.49}}{0.63} & \revmeanstd{\textbf{1.62}}{0.58} & \revmeanstd{\textbf{1.53}}{0.59}
& \revmeanstd{\textbf{1.80}}{0.62} & \revmeanstd{\textbf{1.69}}{0.61} & \revmeanstd{\textbf{1.57}}{0.54} & \revmeanstd{\textbf{1.50}}{0.55} \\
\bottomrule
\end{tabular}
}
\end{table*}

\emph{3) Ego-trajectory planning:}
Table~\ref{tab:trajectory_prediction} further demonstrates the usefulness of the learned world representation for future ego motion. Multimodal WiFo-MiWorld achieves the lowest mean RMSE and MAE over all five prediction steps, reducing the average MAE from 2.97~m for WA-JEPA to 1.50~m. From step~1 to step~5, the mean RMSE of Repeat Last rises from 4.48 to 19.99~m, whereas that of multimodal WiFo-MiWorld rises from 1.42 to 1.80~m. Under RGB-only inference, WiFo-MiWorld also remains better than WA-JEPA, showing that the representation learned from multimodal observations can improve prediction even when the wireless modality is unavailable at deployment.

Overall, the three downstream evaluations demonstrate consistent bidirectional complementarity between visual and wireless observations. CSI improves visual and ego-trajectory planning, while RGB improves channel prediction; at the same time, the unimodal variants retain clear gains over their corresponding pre-trained baselines. These results support the effectiveness of learning a general environmental state rather than treating sensing and communication as independent prediction streams.

\subsection{Zero-shot and Few-Shot Generalization}
\label{sec:fewshot_eval}

\begin{table}[t]
\centering
\caption{{\color{black}Trajectory RMSE (m) under zero-shot and few-shot generalization. The 0\% column denotes direct zero-shot evaluation without target-domain adaptation, while the remaining columns indicate fractions of the target-domain adaptation pool.}}
\label{tab:fewshot_generalization}
\footnotesize
\setlength{\tabcolsep}{1pt}
\renewcommand{\arraystretch}{1.12}
\resizebox{\columnwidth}{!}{%
\begin{tabular}{@{}lccccccc@{}}
\toprule
\multicolumn{8}{l}{(a) Generalization to an unseen system configuration ($N=128$)} \\
\midrule
Method & Input & 0\% & 1\% & 10\% & 25\% & 50\% & 100\% \\
\midrule
WA-JEPA & RGB
& \revmeanstd{5.32}{0.99} & \revmeanstd{4.57}{0.48} & \revmeanstd{4.42}{0.98} & \revmeanstd{2.03}{0.23}
& \revmeanstd{1.55}{0.24} & \revmeanstd{1.24}{0.27} \\

WiFo-MiWorld & RGB
& \revmeanstd{4.12}{0.88} & \revmeanstd{3.20}{0.49} & \revmeanstd{2.51}{0.44} & \revmeanstd{1.94}{0.28}
& \revmeanstd{1.44}{0.35} & \revmeanstd{1.14}{0.22} \\

WiFo-MiWorld & RGB+CSI
& \revmeanstd{\textbf{3.32}}{0.90} & \revmeanstd{\textbf{2.91}}{0.74} & \revmeanstd{\textbf{1.19}}{0.20} & \revmeanstd{\textbf{0.99}}{0.16}
& \revmeanstd{\textbf{0.76}}{0.13} & \revmeanstd{\textbf{0.69}}{0.13} \\
\midrule
\multicolumn{8}{l}{(b) Daytime-to-nighttime transfer} \\
\midrule
Method & Input & 0\% & 1\% & 10\% & 25\% & 50\% & 100\% \\
\midrule
WA-JEPA & RGB
& \revmeanstd{6.18}{0.70} & \revmeanstd{5.32}{1.23} & \revmeanstd{3.97}{0.91} & \revmeanstd{3.50}{0.85}
& \revmeanstd{3.05}{0.50} & \revmeanstd{2.57}{0.54} \\

WiFo-MiWorld & RGB
& \revmeanstd{5.87}{1.01} & \revmeanstd{3.78}{0.74} & \revmeanstd{3.29}{0.48} & \revmeanstd{3.17}{0.55}
& \revmeanstd{2.25}{0.24} & \revmeanstd{2.08}{0.38} \\

WiFo-MiWorld & RGB+CSI
& \revmeanstd{\textbf{3.93}}{0.52} & \revmeanstd{\textbf{3.74}}{0.47} & \revmeanstd{\textbf{3.24}}{0.87} & \revmeanstd{\textbf{3.07}}{0.50}
& \revmeanstd{\textbf{1.66}}{0.43} & \revmeanstd{\textbf{1.25}}{0.30} \\
\bottomrule
\end{tabular}
}
\end{table}

{\color{black}To evaluate generalization to unseen system configurations and visual environments, we consider datasets D9 and D10 in the Generalization set, which feature an antenna configuration of $N=128$ and nighttime visual observations, respectively. Each dataset is partitioned into an adaptation pool of 9,000 frame pairs and a test set of 2,000 frame pairs from disjoint temporal windows. The adaptation fraction ranges from 0\% (zero-shot inference) to 100\% of the adaptation pool, with the test set fixed across all fractions.}

{\color{black}Table~\ref{tab:fewshot_generalization} reports the generalization results in terms of mean RMSE and standard deviation. Under the unseen antenna configuration ($N=128$), multimodal WiFo-MiWorld achieves a mean RMSE of 3.32~m without target-domain adaptation, compared with 4.42~m for WA-JEPA adapted with 10\% of the target data. With 10\% target data, its mean RMSE is 1.19~m, compared with 1.24~m for WA-JEPA at 100\% adaptation. These results indicate improved sample efficiency in terms of mean prediction error.}

{\color{black}Under the daytime-to-nighttime shift, multimodal WiFo-MiWorld also achieves the lowest mean RMSE at every adaptation fraction. The RGB-only variant outperforms WA-JEPA in mean RMSE under both shifts, indicating that the learned multimodal representations remain useful when CSI is unavailable at inference.}

\subsection{Generalization Across Dynamics Backbones}
\label{sec:backbone_eval}

\begin{table}[t]
\centering
\caption{Transfer across dynamics backbones. Backbone sizes are in billions of parameters and trainable counts are in millions. Higher RGB PSNR and lower channel NMSE and trajectory MAE are better. Best values within each backbone pair are bold.}
\label{tab:backbone_transfer}
\scriptsize
\setlength{\tabcolsep}{1.2pt}
\renewcommand{\arraystretch}{1.12}
\begin{tabular*}{0.48\textwidth}{@{\extracolsep{\fill}}lclrrrr@{}}
\toprule
Backbone
& \makecell[c]{Backbone\\size (B)}
& Method
& \makecell[c]{PSNR\\(dB)}
& \makecell[c]{NMSE\\(dB)}
& \makecell[c]{MAE\\(m)}
& \makecell[c]{Trainable\\params. (M)} \\
\midrule
\multirow{2}{*}{WA-JEPA}
& \multirow{2}{*}{0.1}
& Baseline
& 23.35
& -25.18
& 2.97
& 12.42 \\

&
&
+ WiFo-MiWorld
& \textbf{25.96}
& \textbf{-27.40}
& \textbf{1.50}
& 13.21 \\
\midrule
\multirow{2}{*}{VaViM-S}
& \multirow{2}{*}{0.2}
& Baseline
& 24.53
& -25.73
& 2.34
& 12.61 \\

&
&
+ WiFo-MiWorld
& \textbf{26.17}
& \textbf{-27.71}
& \textbf{1.44}
& 13.40 \\
\midrule
\multirow{2}{*}{VaViM-L}
& \multirow{2}{*}{1.2}
& Baseline
& 25.13
& -26.35
& 1.54
& 35.53 \\

&
&
+ WiFo-MiWorld
& \textbf{26.37}
& \textbf{-27.82}
& \textbf{1.06}
& 36.32 \\
\bottomrule
\end{tabular*}
\end{table}

Table~\ref{tab:backbone_transfer} evaluates whether the proposed representation and adaptation strategy depends on a particular dynamics architecture. In all three backbone experiments, the same Stage~1 WFM checkpoint is reused without re-pretraining; only the backbone-specific Stage~2 parameters are optimized. Incorporating WiFo-MiWorld improves RGB prediction, channel prediction, and trajectory prediction for WA-JEPA, VaViM-S, and VaViM-L, covering backbone sizes from 0.1 to 1.2 billion parameters. The consistent gains indicate that the proposed sensing--communication interface is compatible with different model capacities rather than being specific to WA-JEPA. Notably, WiFo-MiWorld with the 0.2-billion-parameter VaViM-S backbone outperforms the unadapted 1.2-billion-parameter VaViM-L backbone in all three task metrics while requiring fewer trainable parameters. This comparison indicates that exploiting complementary sensing--communication observations can improve the performance--capacity trade-off: stronger predictive performance need not rely solely on scaling the dynamics backbone. In this sense, multimodal information provides an additional source of predictive capability beyond model capacity itself.

\subsection{Ablation Experiments}
\label{sec:ablation_eval}

\begin{table}[t]
\centering
\vspace{-2mm}
\caption{Ablation results. Higher RGB PSNR and lower CSI NMSE and trajectory MAE are better. Best values are bold.}
\label{tab:ablation_results}
\footnotesize
\setlength{\tabcolsep}{2pt}
\renewcommand{\arraystretch}{1.12}
\begin{tabular*}{\columnwidth}{@{\extracolsep{\fill}}lccc@{}}
\toprule
Variant
& PSNR (dB)
& NMSE (dB)
& MAE (m) \\
\midrule
Standard
& \textbf{25.96}
& \textbf{-27.40}
& \textbf{1.50} \\
\midrule
Scratch encoder
& 24.01
& -26.10
& 2.18 \\

\shortstack[l]{w/o \(\mathcal L_{tm}\)}
& 24.81
& -26.72
& 1.94 \\

\shortstack[l]{w/o \(\mathcal L_{sp}\)}
& 24.97
& -26.90
& 1.86 \\
\midrule
w/o LoRA
& 24.89
& -26.88
& 1.91 \\
\midrule
Shuffled data
& 23.92
& -24.97
& 5.52 \\

Only RGB learning
& 24.06
& -25.63
& 2.53 \\

w/o action
& 23.95
& -25.11
& 4.13 \\
\bottomrule
\end{tabular*}
\end{table}

Table~\ref{tab:ablation_results} validates the effectiveness of the main components of WiFo-MiWorld. All ablated variants underperform the complete model on RGB prediction, channel prediction, and trajectory prediction. The degradation of the scratch-encoder variant confirms the usefulness of the transferred wireless representation prior, while removing either spatial or temporal reconstruction verifies the contribution of both representation objectives. Temporal reconstruction has a larger effect on model performance, which is consistent with the importance of explicitly learning temporal evolution for future motion. The performance loss without LoRA shows that adapting the inherited dynamics is also necessary after the multimodal observation state is learned. The shuffled RGB--CSI pairs cause the most severe degradation, confirming that meaningful cross-modal correspondence is essential to the proposed joint representation. Finally, the w/o action variant highlights the necessity of world modeling beyond representation learning. Removing action-conditioned transition modeling turns the model into an observation-based predictor and limits its ability to capture future environment evolution.

\subsection{Complexity Analysis}
\label{sec:complexity_eval}

\begin{table}[t]
\centering
\caption{{\color{black}Model size and inference cost. FLOPs and inference time are reported per sample.} Lower values are bold.}
\label{tab:complexity_results}
\footnotesize
\setlength{\tabcolsep}{1pt}
\renewcommand{\arraystretch}{1.12}
\begin{tabular*}{\columnwidth}{@{\extracolsep{\fill}}lccccc@{}}
\toprule
Method
& \shortstack{Total \\params. (M)}
& \shortstack{Trainable\\params. (M)}
& {\color{black}\shortstack{FLOPs\\(G/sample)}}
& {\color{black}\shortstack{Latency\\$B=8$ (ms)}}
& {\color{black}\shortstack{Latency\\$B=1$ (ms)}} \\
\midrule
WA-JEPA
& {\color{black}376.45}
& {\color{black}\textbf{12.42}}
& {\color{black}231.25}
& {\color{black}20.09}
& {\color{black}159.32} \\

WiFo-MiWorld
& {\color{black}\textbf{115.09}}
& {\color{black}13.21}
& {\color{black}\textbf{91.32}}
& {\color{black}\textbf{3.19}}
& {\color{black}\textbf{24.24}} \\
\bottomrule
\end{tabular*}
\end{table}

Table~\ref{tab:complexity_results} compares the parameter and inference costs of WiFo-MiWorld and WA-JEPA.
{\color{black}For both methods, the comparison covers the complete world-model inference path from historical observations and GPS inputs to predicted future scene features, including the observation and ego-motion encoders, dynamics backbone, and associated interface projections, world queries, and LoRA factors, where applicable. Total parameters include all frozen and trainable parameters within this path, whereas adaptation-trainable parameters count only those updated during downstream adaptation. Since both methods employ identical task-specific prediction heads, these heads and their associated sampling iterations are excluded from all complexity metrics to isolate the computational cost of world-state prediction.}
All inference experiments are conducted on an NVIDIA RTX~4090 GPU from the platform described in Section~\ref{sec:experimental_setup}, using identical software and numerical-precision settings for both methods.
{\color{black}The per-sample inference time is obtained by dividing the batch execution time by the batch size. Results at $B=8$ characterize parallel processing efficiency, while those at $B=1$ reflect single-sample inference latency.}

{\color{black}Compared with WA-JEPA, WiFo-MiWorld reduces the total parameter count by 69.4\%, FLOPs by 60.5\%, and per-sample inference time by 84.1\% and 84.8\% at batch sizes~8 and~1, respectively.}
The reduction in model size mainly results from replacing the original visual encoder of WA-JEPA with the more compact multimodal encoder while retaining the pre-trained dynamics backbone.
{\color{black}The slightly higher number of adaptation-trainable parameters reflects the joint optimization of the multimodal interface projections, world queries, and LoRA factors, while the Stage~1 WFM encoder and original dynamics parameters remain frozen.}
These results demonstrate that multimodal sensing--communication world modeling does not necessarily require a larger or more computationally expensive network. With an appropriately designed multimodal encoder and parameter-efficient dynamics adaptation, WiFo-MiWorld improves downstream predictive capability while substantially reducing the computational cost of world-state prediction, achieving a favorable performance--complexity trade-off.



\section{{\color{black}Discussion}}
\label{sec:discussion}

{\color{black}Beyond improving prediction accuracy, WiFo-MiWorld provides a unified predictive representation for proactive communication and embodied decision-making. Translating such predictive capabilities into practical system-level gains opens up several promising research directions.}

{\color{black}From a communication perspective, time-domain CSI prediction can facilitate proactive beamforming to mitigate channel aging, while frequency-domain prediction can provide channel information over unobserved subcarriers for precoding and resource allocation. Further incorporating the predicted environmental states and vehicle trajectories into communication strategies offers an opportunity to improve beamforming performance, achievable rate, and link reliability.}

{\color{black}Realizing these benefits in dynamic embodied environments calls for closed-loop sensing--communication evaluation. Extending existing interactive driving simulators, such as DriveArena \cite{yang2025drivearena} and DrivingSphere \cite{yan2025drivingsphere}, to networked embodied scenarios requires high-fidelity coupling of traffic dynamics, visual rendering, and wireless propagation. Such a platform would enable the joint investigation of communication performance and embodied decision-making under action-dependent feedback.}

{\color{black}Beyond simulation, an important direction is to extend sensing--communication world modeling to real-world environments. Collecting large-scale synchronized RGB--CSI measurements across diverse propagation conditions and wireless configurations remains challenging. Advances in multimodal data acquisition and simulation-to-real transfer would facilitate the development and practical deployment of sensing--communication world models.}

\section{Conclusion}

This paper proposed WiFo-MiWorld, a multimodal sensing--communication world model that integrates complementary wireless representations with pre-trained visual dynamics in a shared predictive state space. A multimodal representation interface and two-stage adaptation strategy enable joint modeling of RGB, CSI, and environmental dynamics while avoiding full-parameter retraining. Experiments across RGB prediction, channel prediction, and ego-trajectory planning demonstrate consistent cross-modal gains, improved few-shot generalization, and compatibility with different dynamics backbones. WiFo-MiWorld further achieves a favorable performance--complexity trade-off, showing that multimodal world modeling does not necessarily require a larger deployed model. These results support the use of sensing--communication world models as an efficient predictive foundation for future networked embodied intelligence.

\section*{About the Authors}\footnotesize\vskip 2mm

\IfFileExists{bios/XuanyuLiu.jpg}{\parpic{\includegraphics[width=22mm,height=30mm]{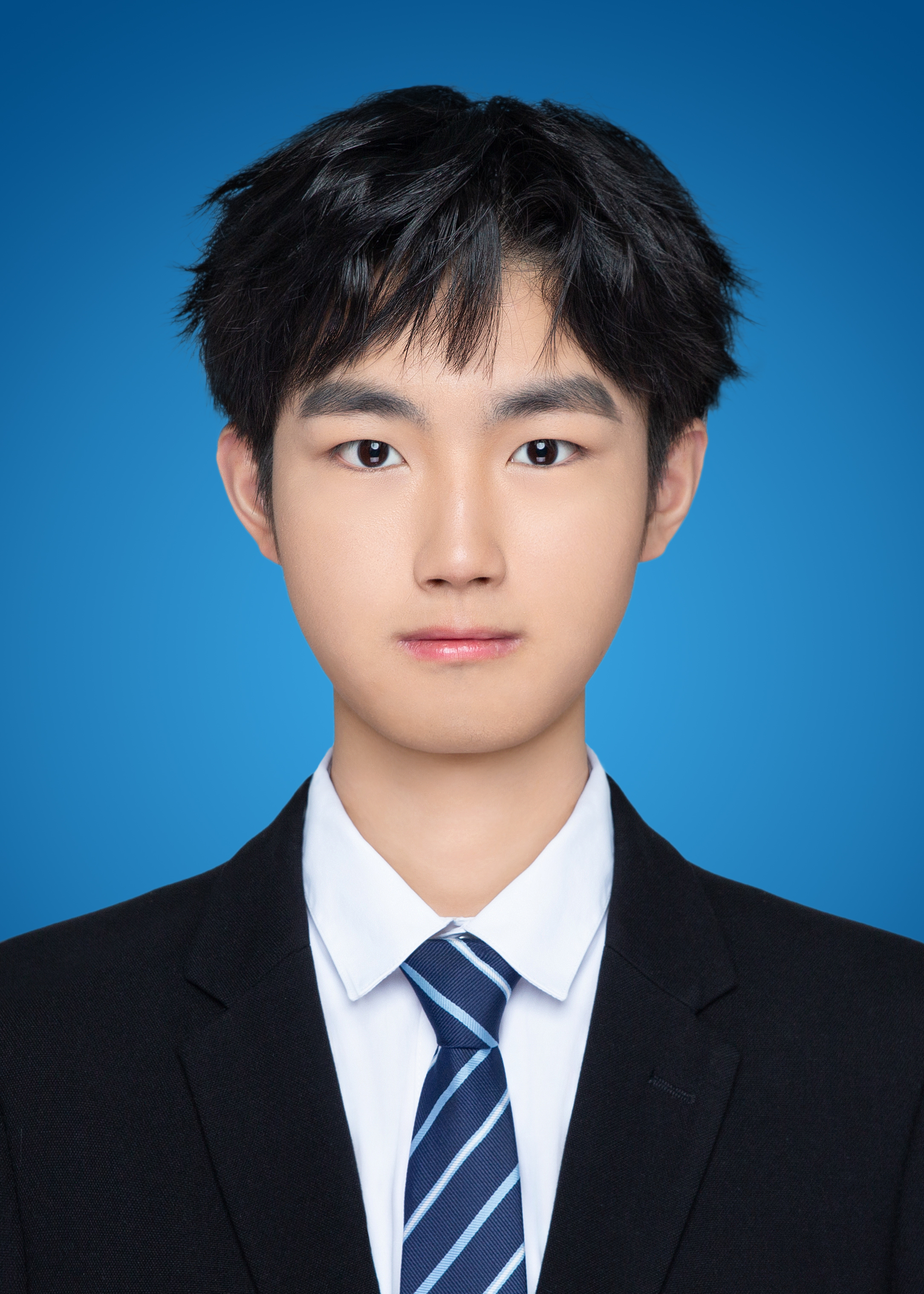}}}{}%
\noindent{\bf Xuanyu Liu} received the B.E. degree from University of Electronic Science and Technology of China, Chengdu, China, in 2025. He is currently pursuing the Ph.D. degree with the School of Electronics, Peking University, Beijing, China. His current research interests include foundation models for wireless communications and the design of communication systems assisted by multi-modal sensing.

\vspace{2mm}

\IfFileExists{bios/XiangCheng.jpg}{\parpic{\includegraphics[width=22mm,height=30mm]{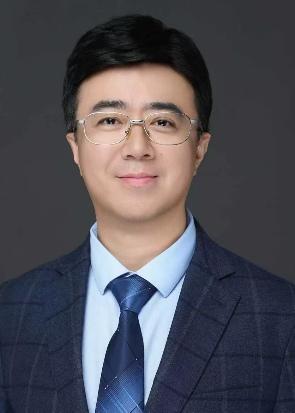}}}{}%
\noindent{\bf Xiang Cheng} received the joint Ph.D. degree from Heriot-Watt University and The University of Edinburgh, Edinburgh, U.K., in 2009. He is currently a Boya Distinguished Professor with Peking University. His research interests include channel modeling, wireless communications, and data analytics. He has published more than 280 journal and conference papers and 12 books, and holds 40 patents. He was a recipient of the IEEE Asia--Pacific Outstanding Young Researcher Award in 2015 and the Xplorer Prize in 2023. His publications have received 4 prestigious international journal best paper awards: the IEEE Communications Society Best Survey Paper Award, the IEEE Communications Society Leonard G. Abraham Prize for the IEEE Journal on Selected Areas in Communications (JSAC), the IET Communications Premium Award, and the Journal of Communications and Information Networks (JCIN) Best Paper Award. He has also received Best Paper Awards at IEEE ITST'12, ICCC'13, ITSC'14, ICC'16, ICNC'17, GLOBECOM'18, ICCS'18, and ICC'19. He has been recognized as a Highly Cited Chinese Researcher since 2020. In 2021 and 2023, he was included in 2 global scientist rankings, namely the World's Top 2\% Scientists released by Stanford University and the list of top computer science scientists released by Guide2Research. He has served as a symposium lead chair, co-chair, and technical program committee member for several international conferences. He led the development of four Chinese standards, including industry and group standards, and participated in the formulation of 10 3GPP international standards and 2 Chinese industry standards. He is currently the Editor-in-Chief of the Journal on Advances in Signal Processing and a Subject Editor of IET Communications. He is also an Associate Editor of IEEE Transactions on Wireless Communications, IEEE Transactions on Intelligent Transportation Systems, IEEE Wireless Communications Letters, and the Journal of Communications and Information Networks. He was a Distinguished Lecturer of the IEEE Vehicular Technology Society.


\end{document}